\documentclass[aps,prl,reprint,floatfix,superscriptaddress,amsmath,amssymb,longbibliography]{revtex4-2}
\usepackage{graphicx}
\usepackage{hyperref}
\hypersetup{colorlinks=true,citecolor=blue,linkcolor=blue,urlcolor=blue}

\begin{document}

\title{Thermal Diffusivity at a Radio Pulsar's Surface}
\author{Tong Zhao}
\affiliation{State Key Laboratory of Nuclear Physics and Technology, and School of Physics, Peking University, Beijing 100871, China}
\affiliation{Kavli Institute for Astronomy and Astrophysics, Peking University, Beijing 100871, China}
\author{Shunshun Cao}
\affiliation{State Key Laboratory of Nuclear Physics and Technology, and School of Physics, Peking University, Beijing 100871, China}
\affiliation{Kavli Institute for Astronomy and Astrophysics, Peking University, Beijing 100871, China}
\author{Kejia Lee}
\affiliation{Kavli Institute for Astronomy and Astrophysics, Peking University, Beijing 100871, China}
\affiliation{National Astronomical Observatories, Chinese Academy of Sciences, Beijing 100012, China}
\author{Renxin Xu}
\affiliation{State Key Laboratory of Nuclear Physics and Technology, and School of Physics, Peking University, Beijing 100871, China}
\affiliation{Kavli Institute for Astronomy and Astrophysics, Peking University, Beijing 100871, China}
\date{\today}

\begin{abstract}
Thermal diffusivity is crucial for understanding the nature of dense matter in neutron stars. 
With a novel method to combine the radio and X-ray observations of a mode-switch pulsar, PSR B0943+10, we obtain the area, temperature and the cooling time scale of a small patch heated by the magnetospheric current inside the polar cap.
If the heat spreads mainly sideways, a cooling time of 10 minutes would imply a diffusivity of $\sim3\times10^5~{\rm cm^2\,s^{-1}}$, which could be very meaningful to understand the structure of neutron stars. Future advanced facilities (e.g. eXTP and NewAthena) are expected to improve the measurement.
\end{abstract}
\maketitle

\textit{Introduction.}---The equation of state of matter in neutron star interiors is a central problem in nonperturbative quantum chromodynamics~\cite{Heiselberg2000,Baym2018}, while neutron star surface connects the interior equation-of-state to the external radiative processes. Surface conditions, like crust deformation~\cite{Ushomirsky2000,owen2005}, superfluidity~\cite{chamel2013,Haskell2015}, atmosphere constitution~\cite{Salmi2023}, and pair cascade~\cite{Philippov2020}, are related to multimessage astrophysical phenomena of neutron stars.

Among physical quantities of neutron star surface, thermal diffusivity has been paid much attention due to observational progress on thermal X-ray pulsars. Its value depends on heat transport and heat capacity in a plasma, a degenerate electron gas, or an ion lattice~\cite{baiko1998,page2002,Chamel2008,igoshev2021,baiko2026}. Thermonuclear X-ray bursts and cooling after prolonged accretion have constrained heat transport in neutron star oceans and crusts~\cite{CummingMacbeth2004,Cumming2006,BrownCumming2009}. But these inferences depend on the composition and history of accreted layers. Nevertheless, clean measurements should be necessary, especially for isolated pulsars without accretion.

In this Letter, we combine the size of a heated patch inferred from X-ray pulsations with the timing of mode switches to estimate the diffusivity required for a given cooling time. Our target is PSR~B0943$+$10, an isolated pulsar that alternates between a radio-bright (B) mode and a radio-quiet (Q) mode~\cite{Suleymanova1984,DeshpandeRankin2001}. Simultaneous radio and X-ray observations revealed that the pulsar brightens in X-rays as it enters Q mode~\cite{Hermsen2013,Mereghetti2016}. Mereghetti \textit{et al.}~\cite{Mereghetti2016} associated the precursor component in Q mode radio pulsation with a possible increase in the return current. Cao \textit{et al.}~\cite{Cao2024} located the precursor radio emission higher above the main pulse radio emission, and suggest that more energetic particles radiate the precursor. Returning along a narrow bundle of field lines, these particles could heat a small footprint whose area is accessible through X-ray modeling. The interpretation of X-ray pulsations depends on the viewing geometry of pulsar, but the geometry was only weakly constrained by previous radio observations~\cite{DeshpandeRankin2001}. Recent precise polarimetry with the Five-hundred-meter Aperture Spherical radio Telescope (FAST) places the magnetic axis and the line of sight at approximately $138^\circ$ and $125^\circ$ to the spin axis, respectively~\cite{Cao2024}.  We use this geometry to model the X-ray pulsation, and to test if the X-ray onset in Q mode is caused by an extra patch arising at pulsar surface. 

\begin{figure*}[t]
\centering
\includegraphics[width=.91\textwidth]{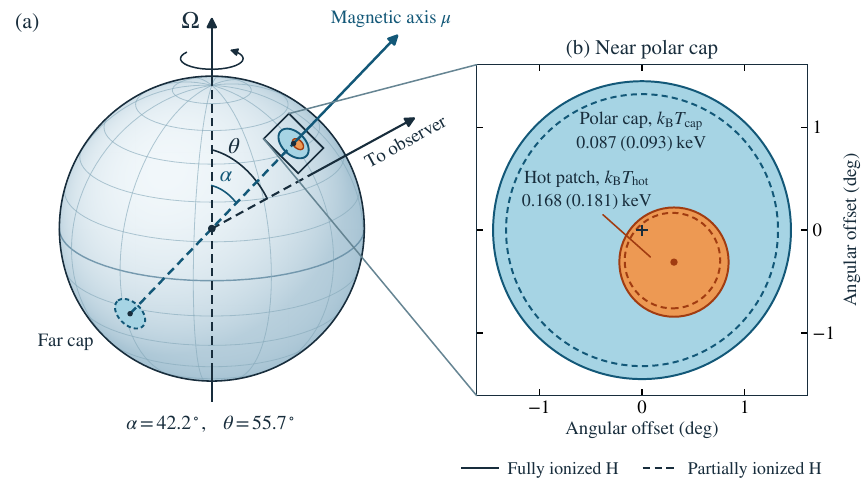}
\caption{\label{fig:geometry}Model~2 at the posterior medians. (a) Three-dimensional view at the rotational phase when the near cap passes closest to the observer. The magnetic axis $\mu$ and the line of sight make angles $\alpha$ and $\theta$ with the spin axis $\Omega$, respectively, for the fully ionized fit. The magnetic axis passes through the centers of both polar caps (black dots). Both caps are enlarged for clarity. (b) Close-up of the framed region in (a). Solid and dashed outlines show the fully and partially ionized hydrogen fits, respectively. Temperatures in parentheses are for partially ionized hydrogen. In B mode the entire cap is at $T_{\rm cap}$. In Q mode the orange patch heats up to $T_{\rm hot}$. The cross and orange dot mark the cap and patch centers for the fully ionized fit. The direction of the offset is illustrative.}
\end{figure*}

\textit{Pulse profiles and surface heating.}---To locate the heated areas at pulsar surface, we compare four models of the surface temperature distribution, each with two antipodal circular caps. In Model~1, the two caps are identical within each mode. Their common temperature and angular radius, as well as the location of the heated footprints, can change between modes. The heated areas can move as the current distribution changes even if the magnetic axis stays fixed. In Model~2, both caps retain their positions, angular radius $\rho_{\rm cap}$, and underlying temperature $T_{\rm cap}$. An extra circular heating area with angular radius $\rho_{\rm hot}$ and temperature $T_{\rm hot}>T_{\rm cap}$ is added to the Q mode, only at one pole (Fig.~\ref{fig:geometry}). Comparing Q mode with B mode, at each photon energy and rotational phase, the excess flux due to the extra patch is 
\begin{equation}
 F_{\rm Q}-F_{\rm B}=H(T_{\rm hot})-H(T_{\rm cap}),
 \label{eq:excess}
\end{equation}
where $H(T)$ is the contribution of the patch at temperature $T$. The subtraction in Eq.~\eqref{eq:excess} avoids counting the same cooler area twice. The cooler cap can supply much of the soft flux while the extra patch contributes more strongly at higher energies. The energy dependence of the pulse shape thus tests whether the cooler emission persists.

Compared with Model~2, Model~3 adds the Q mode extra patch at both poles. This is for testing if the mode switch originate locally at one pole, or it reflect a global reconfiguration of magnetospheric currents~\cite{Hermsen2013,Timokhin2010} at both poles.

Model~4 tests whether the poles can respond differently without extra patchs, and whether Model~2 is preferred because of the extra independent temperature. In Model~4, the caps retain their positions and common radius, but with four independent temperatures, one per pole and per mode.

In the FAST measured geometry~\cite{Cao2024}, the magnetic inclination $\alpha=42^\circ\pm2^\circ$ and impact angle $\beta=14^\circ\pm4^\circ$ give an observer inclination $\theta=\alpha+\beta=56^\circ\pm4.5^\circ$. We adopt independent Gaussian priors on the cap colatitude and $\theta$ from these estimates. We draw the colatitude separately for each mode in Model~1 but only once for both modes in Models~2-4.

We jointly fit 0.5-2.0 keV data from 12 \textit{XMM-Newton} observations and 34 Neutron Star Interior Composition Explorer (NICER) visits. By comparing to radio observations, the \textit{XMM-Newton} EPIC-pn profiles and MOS1 and MOS2 spectra could be separated by mode~\cite{Hermsen2013,Mereghetti2016}. Most NICER visits lack simultaneous radio coverage, and we model their flux as $(1-f_{\rm Q})F_{\rm B}+f_{\rm Q}F_{\rm Q}$ with a free Q-mode exposure fraction $f_{\rm Q}$.

We include relativistic light bending~\cite{Pechenick1983} and repeat each fit with fully and partially ionized nonmagnetic hydrogen atmospheres~\cite{Heinke2009,Salmi2023}. We fold the thermal flux through the individual detector responses, and marginalize over the phase-independent background and unpulsed emission in each energy band. Models~1--3 each have 15 free parameters and Model~4 has 14. Details of the fits are given in the End Matter.

\begin{table}[tb]
\caption{\label{tab:fits}Joint fits to the \textit{XMM-Newton} and NICER data. The upper rows give the log evidence for each model and its numerical uncertainty. The lower rows give Model~2 posterior medians and central 68\% intervals.}
\begin{ruledtabular}
\begin{tabular}{lcc}
Quantity & Fully ionized H & Partially ionized H\\
\hline
$\ln Z_1$ & $-13313.48\pm0.17$ & $-13313.21\pm0.12$\\
$\ln Z_2$ & $-13307.68\pm0.12$ & $-13307.38\pm0.11$\\
$\ln Z_3$ & $-13308.98\pm0.14$ & $-13308.26\pm0.12$\\
$\ln Z_4$ & $-13310.53\pm0.14$ & $-13310.04\pm0.12$\\
\hline
$\rho_{\rm cap}$ (deg) & $1.45^{+3.17}_{-0.96}$ & $1.32^{+2.44}_{-0.84}$\\
$\rho_{\rm hot}$ (deg) & $0.53^{+0.88}_{-0.32}$ & $0.47^{+0.69}_{-0.25}$\\
$k_{\rm B}T_{\rm cap}$ (keV) & $0.087^{+0.024}_{-0.027}$ & $0.093^{+0.034}_{-0.027}$\\
$k_{\rm B}T_{\rm hot}$ (keV) & $0.168^{+0.045}_{-0.040}$ & $0.181^{+0.049}_{-0.043}$\\
\end{tabular}
\end{ruledtabular}
\end{table}

Table~\ref{tab:fits} gives the log evidence for each model. With fully and partially ionized hydrogen, the joint data favor Model~2 over Model~1 by factors of 330 and 341, respectively (203 and 320 with \textit{XMM-Newton} alone). The joint Bayes factors favoring Model~2 are 17.3 and 14.2 over Model~4, but only 3.68 and 2.42 over Model~3.

The data thus favor localized heating but distinguish weakly between one-pole and two-pole heated extra patches. In Model~3 the far patch contributes little to the observed pulse because we see it at a large angle to its surface normal. A global current change could also heat the poles unequally. We therefore cannot tell whether the mode switch is local or global.

Both atmospheres give a median temperature ratio $T_{\rm hot}/T_{\rm cap}=1.84$ and a patch of angular radius about $0.5^\circ$ within a cap of about $1.4^\circ$. The patch position remains too uncertain to identify a specific bundle of magnetic field lines, and is thus not able to be directly compared to the position of radio pulse precursor.

\textit{X-ray brightness after a mode switch.}---We align the X-ray data at the November 2014 mode switches reported by Mereghetti \textit{et al.}~\cite{Mereghetti2016}. We require contiguous intervals of opposite modes to exclude episodes already in progress when radio coverage began. We stack five Q-to-B and five B-to-Q transitions from the same observations. Each new mode lasts at least 50 min, with positive live exposure in every window in all three \textit{XMM-Newton} cameras.

\begin{figure}[t]
\centering
\includegraphics[width=\columnwidth]{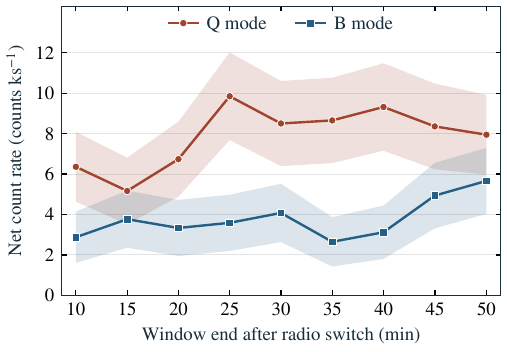}
\caption{\label{fig:switch}Net 0.5-2.0~keV count rate after radio switches into Q mode (red circles) and B mode (blue squares). Each point gives the sum of the pn, MOS1, and MOS2 rates over the 10~min ending at the plotted time. Each camera rate is the total background-subtracted count divided by the total live exposure over five transitions in the indicated direction. Shading shows $\pm1$ standard error propagated from source and background counts. Adjacent windows overlap by about 5~min.}
\end{figure}

Our 10-min window spans 547 rotations and advances by about 5 min (Fig.~\ref{fig:switch}). For each camera and episode we subtract the local background scaled to the source aperture. We divide each camera's net counts by its live exposure, both summed over five episodes, and add the three rates.

Over the first 50 min, the mean rates are $7.73\pm0.88$ in Q and $3.79\pm0.63$ in B, in counts per kilosecond. In the first 10 min the corresponding rates are $6.36\pm1.73$ and $2.88\pm1.27$, a difference of only $1.6\sigma$. The Q-mode rate rises slightly at first, and the B-mode rate shows no clear trend. Both are consistent with constant rates within each mode. The small number of photons and the several-minute precision of the radio timetable limit our ability to resolve the transition.

\textit{From a mode switch to thermal diffusivity.}---Suppose the extra return current ceases when the precursor component in radio pulsation disappears, while the heating of the underlying caps continues. The mode switch then marks the onset of cooling. Equating the area of the spherical patch to $\pi r_s^2$ gives $r_s=2R\sin(\rho_{\rm hot}/2)$ for stellar radius $R$. The joint Model~2 fits give $r_s=127^{+177}_{-72}$ m and $112^{+140}_{-57}$ m for fully and partially ionized hydrogen, respectively.

We distinguish the particle stopping depth from the vertical extent $\Delta z$ of the temperature perturbation at the switch. Even if the particles stop close to the surface~\cite{atmosphere}, heat can diffuse inward throughout a Q mode episode. Near a magnetic pole heat can spread more readily along the nearly radial field than across it~\cite{Geppert2017}. For example, in 50 min of heating the vertical diffusion length could reach about $2.2r_s$ if diffusion across $r_s$ takes 10 min and diffusion is isotropic (End Matter). This motivates testing $\Delta z>r_s$. The X-rays alone leave $\Delta z$ unknown.

We approximate the heated region by a cylinder and write $u(r,z,t)=T(r,z,t)-T_{\rm B}(r,z)$ for the excess over the steady B-mode temperature at lateral distance $r$ and depth $z$. For constant lateral and vertical diffusivities $\alpha_h$ and $\alpha_z$, the axisymmetric diffusion equation is
\begin{equation}
 \partial_t u=\frac{\alpha_h}{r}\partial_r(r\partial_r u)
             +\alpha_z\partial_z^2 u .
 \label{eq:heat}
\end{equation}
If diffusion dominates radiative losses, the terms in Eq.~\eqref{eq:heat} give the characteristic local cooling rate
\begin{equation}
 \frac{1}{t_{\rm cool}}\sim
 \frac{\alpha_h}{r_s^2}+\frac{\alpha_z}{(\Delta z)^2}.
 \label{eq:diff}
\end{equation}
For isotropic transport, $\Delta z>r_s$ makes the lateral term larger. In a magnetized layer the corresponding condition is $\Delta z/r_s>\sqrt{\alpha_z/\alpha_h}$. When the lateral term dominates, we can eliminate the depth and obtain
\begin{equation}
 \alpha_h\sim\frac{r_s^2}{t_{\rm cool}}
 =\frac{r_s^2}{q\,t_{\rm obs}},\qquad
 q=\sqrt{1-\frac{2GM}{Rc^2}},
 \label{eq:lateral}
\end{equation}
where $t_{\rm obs}$ is the decay time seen by a distant observer.

Applying Eq.~\eqref{eq:lateral} to the fully ionized posterior gives
\begin{equation}
 \alpha_h\sim 3.1\times10^5
 \left(\frac{600~{\rm s}}{t_{\rm obs}}\right)
 {\rm cm^2\,s^{-1}} .
 \label{eq:scale}
\end{equation}
Partial ionization gives a coefficient of $2.4\times10^5$ in the same units. The 600 s in Eq.~\eqref{eq:scale} comes from the window width in Fig.~\ref{fig:switch}. The decay is unresolved and could last longer. Even at fixed duration the central 68\% interval for the fully ionized coefficient spans $6.0\times10^4$ to $1.8\times10^6~{\rm cm^2\,s^{-1}}$.

For scale, we convert the classical Spitzer conductivity~\cite{Armillotta2016} to a diffusivity $\alpha_{\rm Sp}=\kappa_{\rm Sp}/(\rho c_p)$ of about $4.9\times10^2~{\rm cm^2\,s^{-1}}$ for fully ionized hydrogen at the fitted patch temperature and a reference atmospheric density of $0.12~{\rm g\,cm^{-3}}$. Our fully ionized estimate for a 10-min decay exceeds this value by a factor of about 650. The ratio depends strongly on density (End Matter). The reference plasma serves only as a benchmark for the unknown transport in a deep magnetized layer.

If the diffusivity is contributed by the stellar dense matter, like in the case of strangeon star~\citep{yx2011}, the estimation could be made for a strongly degenerated and ultrarelativistic electron system. For temperatures well below the electron plasma temperature, electron-electron scattering is dominated by the exchange of transverse plasmons. Combining Eqs. (2), (8), and (20) of Ref.~\cite{sy2006}, the effective electron-electron collision frequency for thermal transport can be expressed as

\begin{equation}
    \nu_{ee}\sim\frac{\alpha_{\mathrm{em}}k_{B}T}{\hbar}
    \label{eq:nu_ee}
\end{equation}

\noindent where $\alpha_{\mathrm{em}}=e^{2}/\hbar c$ is the fine-structure constant, and $k_{B}$ is Boltzmann constant. Assuming that electron-electron scattering dominates the thermal relaxation of electrons, the corresponding thermal diffusivity is

\begin{equation}
    \alpha_{h}=\frac{c^{2}}{3\nu_{ee}}\sim\frac{\hbar c^{2}}{3\alpha_{\rm em}k_{B}T}\sim 3\times 10^{5}\times(T/10^{6}\rm K)\rm cm^{2}s^{-1}
    \label{eq:diffu_ee}
\end{equation}

\textit{Conclusion.}---The modeling of pulse profiles favors extra localized heating in Q mode, but cannot tell between one-pole heating and two-poles heating, leaving the question whether the magnetospheric change extends to both poles open. If the current fades rapidly and lateral diffusion controls the decay, the measured patch radius and cooling time would give the thermal diffusivity without an independent heating-depth estimate. The inferred thermal diffusivity seems much larger than that of a conventional neutron star, but might be acceptable if quarks are clustered as strangeons in a strange star. In the future, with simultaneous observations, FAST could time the disappearance of the Q mode radio precursor component, while eXTP~\cite{eXTP2025b} and NewAthena~\cite{newathena} will improve the heating modeling. 


\textit{Data availability.}---The event lists are public in the \href{https://nxsa.esac.esa.int/nxsa-web/}{\textit{XMM-Newton} Science Archive} and \href{https://heasarc.gsfc.nasa.gov/}{HEASARC}. Observation identifiers are given in the End Matter. The radio intervals are published in Refs.~\cite{Hermsen2013,Mereghetti2016}.

\bibliography{PRL}

@article{Baym2018,
  author = {Baym, G. and Hatsuda, T. and Kojo, T. and Powell, P. D. and Song, Y. and Takatsuka, T.},
  title = {{From hadrons to quarks in neutron stars: a review}},
  journal = {Rep. Prog. Phys.},
  year = {2018},
  volume = {81},
  pages = {056902},
  doi = {10.1088/1361-6633/aaae14}
}

@ARTICLE{Heiselberg2000,
       author = {{Heiselberg}, H. and {Hjorth-Jensen}, M.},
        title = "{Phases of dense matter in neutron stars}",
      journal = {Phys. Rep.},
         year = 2000,
        month = may,
       volume = {328},
       number = {5-6},
        pages = {237-327},
          doi = {10.1016/S0370-1573(99)00110-6},
archivePrefix = {arXiv},
       eprint = {nucl-th/9902033},
 primaryClass = {nucl-th},
       adsurl = {https://scixplorer.org/abs/2000PhR...328..237H}
}

@article{Ushomirsky2000,
  author = {Ushomirsky, G. and Cutler, C. and Bildsten, L.},
  title = {{Deformations of accreting neutron star crusts and gravitational wave emission}},
  journal = {Mon. Not. R. Astron. Soc.},
  year = {2000},
  volume = {319},
  pages = {902},
  doi = {10.1046/j.1365-8711.2000.03938.x}
}

@ARTICLE{owen2005,
       author = {{Owen}, Benjamin J.},
        title = "{Maximum Elastic Deformations of Compact Stars with Exotic Equations of State}",
      journal = {\prl},
         year = 2005,
        month = nov,
       volume = {95},
       number = {21},
          eid = {211101},
        pages = {211101},
          doi = {10.1103/PhysRevLett.95.211101},
archivePrefix = {arXiv},
       eprint = {astro-ph/0503399},
 primaryClass = {astro-ph},
       adsurl = {https://scixplorer.org/abs/2005PhRvL..95u1101O}
}

@article{Haskell2015,
  author = {Haskell, B. and Melatos, A.},
  title = {{Models of pulsar glitches}},
  journal = {Int. J. Mod. Phys. D},
  year = {2015},
  volume = {24},
  pages = {1530008},
  doi = {10.1142/S0218271815300086}
}

@ARTICLE{chamel2013,
       author = {{Chamel}, N.},
        title = "{Crustal Entrainment and Pulsar Glitches}",
      journal = {\prl},
         year = 2013,
        month = jan,
       volume = {110},
       number = {1},
          eid = {011101},
        pages = {011101},
          doi = {10.1103/PhysRevLett.110.011101},
archivePrefix = {arXiv},
       eprint = {1210.8177},
 primaryClass = {astro-ph.HE},
       adsurl = {https://scixplorer.org/abs/2013PhRvL.110a1101C}
}

@article{Salmi2023,
  author = {{Salmi}, Tuomo and {Vinciguerra}, Serena and {Choudhury}, Devarshi and {Watts}, Anna L. and {Ho}, Wynn C.~G. and {Guillot}, Sebastien and {Kini}, Yves and {Dorsman}, Bas and {Morsink}, Sharon M. and {Bogdanov}, Slavko},
  title = {{Atmospheric Effects on Neutron Star Parameter Constraints with NICER}},
  journal = {Astrophys. J.},
  year = {2023},
  volume = {956},
  pages = {138},
  doi = {10.3847/1538-4357/acf49d}
}

@article{Philippov2020,
  author = {Philippov, A. and Timokhin, A. and Spitkovsky, A.},
  title = {{Origin of Pulsar Radio Emission}},
  journal = {Phys. Rev. Lett.},
  year = {2020},
  volume = {124},
  pages = {245101},
  doi = {10.1103/PhysRevLett.124.245101}
}

@ARTICLE{baiko1998,
       author = {{Baiko}, D.~A. and {Kaminker}, A.~D. and {Potekhin}, A.~Y. and {Yakovlev}, D.~G.},
        title = "{Ion Structure Factors and Electron Transport in Dense Coulomb Plasmas}",
      journal = {\prl},
         year = 1998,
        month = dec,
       volume = {81},
       number = {25},
        pages = {5556-5559},
          doi = {10.1103/PhysRevLett.81.5556},
archivePrefix = {arXiv},
       eprint = {physics/9811052},
 primaryClass = {physics.plasm-ph},
       adsurl = {https://scixplorer.org/abs/1998PhRvL..81.5556B}
}

@ARTICLE{page2002,
       author = {{Page}, Dany and {Usov}, Vladimir V.},
        title = "{Thermal Evolution and Light Curves of Young Bare Strange Stars}",
      journal = {\prl},
         year = 2002,
        month = sep,
       volume = {89},
       number = {13},
          eid = {131101},
        pages = {131101},
          doi = {10.1103/PhysRevLett.89.131101},
archivePrefix = {arXiv},
       eprint = {astro-ph/0204275},
 primaryClass = {astro-ph},
       adsurl = {https://scixplorer.org/abs/2002PhRvL..89m1101P}
}

@ARTICLE{igoshev2021,
       author = {{Igoshev}, Andrei P. and {Hollerbach}, Rainer and {Wood}, Toby and {Gourgouliatos}, Konstantinos N.},
        title = "{Strong toroidal magnetic fields required by quiescent X-ray emission of magnetars}",
      journal = {Nature Astronomy},
         year = 2021,
        month = jan,
       volume = {5},
        pages = {145-149},
          doi = {10.1038/s41550-020-01220-z},
archivePrefix = {arXiv},
       eprint = {2010.08553},
 primaryClass = {astro-ph.HE},
       adsurl = {https://scixplorer.org/abs/2021NatAs...5..145I}
}

@ARTICLE{baiko2026,
       author = {{Baiko}, D.~A. and {Chugunov}, A.~I.},
        title = "{Crust Glass Formation Reveals the Neutron Star Birth Properties in IGR J17480-2446}",
      journal = {\prl},
         year = 2026,
        month = jul,
       volume = {137},
       number = {3},
          eid = {031402},
        pages = {031402},
          doi = {10.1103/xxb4-7zc8},
archivePrefix = {arXiv},
       eprint = {2606.22227},
 primaryClass = {astro-ph.HE},
       adsurl = {https://scixplorer.org/abs/2026PhRvL.137c1402B}
}

@article{atmosphere,
  author = {{Salmi}, Tuomo and {Suleimanov}, Valery F. and {N{\"a}ttil{\"a}}, Joonas and {Poutanen}, Juri},
  title = {{Magnetospheric return-current-heated atmospheres of rotation-powered millisecond pulsars}},
  journal = {Astron. Astrophys.},
  year = {2020},
  volume = {641},
  pages = {A15},
  doi = {10.1051/0004-6361/202037824}
}

@article{Chamel2008,
  author = {Chamel, N. and Haensel, P.},
  title = {{Physics of Neutron Star Crusts}},
  journal = {Living Rev. Relativ.},
  year = {2008},
  volume = {11},
  pages = {10},
  doi = {10.12942/lrr-2008-10}
}

@article{CummingMacbeth2004,
  author = {Cumming, A. and Macbeth, J.},
  title = {{The Thermal Evolution following a Superburst on an Accreting Neutron Star}},
  journal = {Astrophys. J. Lett.},
  year = {2004},
  volume = {603},
  pages = {L37--L40},
  doi = {10.1086/382873}
}

@article{Cumming2006,
  author = {Cumming, A. and Macbeth, J. and {in 't Zand}, J. J. M. and Page, D.},
  title = {{Long Type I X-Ray Bursts and Neutron Star Interior Physics}},
  journal = {Astrophys. J.},
  year = {2006},
  volume = {646},
  pages = {429--451},
  doi = {10.1086/504698}
}

@article{BrownCumming2009,
  author = {Brown, E. F. and Cumming, A.},
  title = {{Mapping Crustal Heating with the Cooling Light Curves of Quasi-Persistent Transients}},
  journal = {Astrophys. J.},
  year = {2009},
  volume = {698},
  pages = {1020--1032},
  doi = {10.1088/0004-637X/698/2/1020}
}

@article{Suleymanova1984,
  author = {Suleymanova, S. A. and Izvekova, V. A.},
  title = {{The detection of two modes in the radiation of the pulsar PSR 0943+10 at the meter wavelengths}},
  journal = {Astron. Zh.},
  year = {1984},
  volume = {61},
  pages = {53--59}
}

@article{DeshpandeRankin2001,
  author = {Deshpande, A. A. and Rankin, J. M.},
  title = {{The topology and polarization of sub-beams associated with the `drifting' sub-pulse emission of pulsar B0943+10 -- I. Analysis of Arecibo 430- and 111-MHz observations}},
  journal = {Mon. Not. R. Astron. Soc.},
  year = {2001},
  volume = {322},
  pages = {438--460},
  doi = {10.1046/j.1365-8711.2001.04079.x}
}

@article{Hermsen2013,
  author = {{Hermsen}, W. and {Hessels}, J.~W.~T. and {Kuiper}, L. and others},
  title = {{Synchronous X-ray and Radio Mode Switches: A Rapid Global Transformation of the Pulsar Magnetosphere}},
  journal = {Science},
  year = {2013},
  volume = {339},
  pages = {436},
  doi = {10.1126/science.1230960}
}

@ARTICLE{sy2006,
       author = {{Shternin}, P.~S. and {Yakovlev}, D.~G.},
        title = "{Electron thermal conductivity owing to collisions between degenerate electrons}",
      journal = {\prd},
         year = 2006,
        month = aug,
       volume = {74},
       number = {4},
          eid = {043004},
        pages = {043004},
          doi = {10.1103/PhysRevD.74.043004},
       adsurl = {https://scixplorer.org/abs/2006PhRvD..74d3004S}
}

@ARTICLE{yx2011,
       author = {{Yu}, M. and {Xu}, R.~X.},
        title = "{Toward an understanding of thermal X-ray emission of pulsars}",
      journal = {Astroparticle Physics},
         year = 2011,
        month = jan,
       volume = {34},
       number = {6},
        pages = {493-502},
          doi = {10.1016/j.astropartphys.2010.10.017},
       adsurl = {https://scixplorer.org/abs/2011APh....34..493Y}
}

@ARTICLE{newathena,
       author = {{Cruise}, Mike and {Guainazzi}, Matteo and {Aird}, James and {Carrera}, Francisco J. and {Costantini}, Elisa and {Corrales}, Lia and {Dauser}, Thomas and {Eckert}, Dominique and {Gastaldello}, Fabio and {Matsumoto}, Hironori and et al.},
        title = "{The NewAthena mission concept in the context of the next decade of X-ray astronomy}",
      journal = {Nature Astronomy},
         year = 2025,
        month = jan,
       volume = {9},
        pages = {36-44},
          doi = {10.1038/s41550-024-02416-3},
       adsurl = {https://scixplorer.org/abs/2025NatAs...9...36C}
}

@article{Mereghetti2016,
  author = {Mereghetti, S. and Kuiper, L. and Tiengo, A. and others},
  title = {{A Deep Campaign to Characterize the Synchronous Radio/X-Ray Mode Switching of PSR B0943+10}},
  journal = {Astrophys. J.},
  year = {2016},
  volume = {831},
  pages = {21},
  doi = {10.3847/0004-637X/831/1/21}
}

@article{Cao2024,
  author = {Cao, S. and Jiang, J. and Dyks, J. and others},
  title = {{PSR B0943+10: Mode Switch, Polar Cap Geometry, and Orthogonally Polarized Radiation}},
  journal = {Astrophys. J.},
  year = {2024},
  volume = {973},
  pages = {56},
  doi = {10.3847/1538-4357/ad60c5}
}

@article{Pechenick1983,
  author = {{Pechenick}, K.~R. and {Ftaclas}, C. and {Cohen}, J.~M.},
  title = {{Hot spots on neutron stars - The near-field gravitational lens}},
  journal = {Astrophys. J.},
  year = {1983},
  volume = {274},
  pages = {846-857},
  doi = {10.1086/161498}
}

@article{Heinke2009,
  author = {{Ho}, Wynn C.~G. and {Heinke}, Craig O.},
  title = {{A neutron star with a carbon atmosphere in the Cassiopeia A supernova remnant}},
  journal = {Nature},
  year = {2009},
  volume = {462},
  pages = {71-73},
  doi = {10.1038/nature08525}
}

@article{eXTP2025b,
  author = {{Li}, Ang and {Watts}, Anna L. and {Zhang}, Guobao and others},
  title = {{Dense matter in neutron stars with eXTP}},
  journal = {Science China Physics, Mechanics, and Astronomy},
  year = {2025},
  volume = {68},
  pages = {119503},
  doi = {10.1007/s11433-025-2761-4}
}

@article{Kumar2025,
  author = {Kumar, P. and Taylor, G. B. and Stovall, K. and Dowell, J. and White, S. M.},
  title = {{A Multifrequency Census of 100 Pulsars below 100 MHz with LWA: A Systematic Study of Flux Density, Spectra, Timing, Dispersion, Polarization, and Its Variation from a Decade of Observations}},
  journal = {Astrophys. J.},
  year = {2025},
  volume = {982},
  pages = {132},
  doi = {10.3847/1538-4357/adb97a}
}

@article{Wilms2000,
  author = {Wilms, J. and Allen, A. and McCray, R.},
  title = {{On the Absorption of X-Rays in the Interstellar Medium}},
  journal = {Astrophys. J.},
  year = {2000},
  volume = {542},
  pages = {914},
  doi = {10.1086/317016}
}

@article{Ozel2012,
  author = {{\"O}zel, F. and Psaltis, D. and Narayan, R. and {Santos Villarreal}, A.},
  title = {{On the Mass Distribution and Birth Masses of Neutron Stars}},
  journal = {Astrophys. J.},
  year = {2012},
  volume = {757},
  pages = {55},
  doi = {10.1088/0004-637X/757/1/55}
}

@article{He2013,
  author = {He, C. and Ng, C.-Y. and Kaspi, V. M.},
  title = {{The Correlation between Dispersion Measure and X-Ray Column Density from Radio Pulsars}},
  journal = {Astrophys. J.},
  year = {2013},
  volume = {768},
  pages = {64},
  doi = {10.1088/0004-637X/768/1/64}
}

@article{Buchner2021,
  author = {Buchner, J.},
  title = {{UltraNest -- a robust, general purpose Bayesian inference engine}},
  journal = {Journal of Open Source Software},
  year = {2021},
  volume = {6},
  pages = {3001},
  doi = {10.21105/joss.03001}
}

@article{Geppert2017,
  author = {Geppert, U.},
  title = {{Magneto--Thermal Evolution of Neutron Stars with Emphasis to Radio Pulsars}},
  journal = {J. Astrophys. Astron.}, year = {2017}, volume = {38}, pages = {46},
  doi = {10.1007/s12036-017-9460-y}
}

@article{Timokhin2010,
  author = {Timokhin, A. N.},
  title = {{A model for nulling and mode changing in pulsars}},
  journal = {Mon. Not. R. Astron. Soc.}, year = {2010}, volume = {408}, pages = {L41--L45},
  doi = {10.1111/j.1745-3933.2010.00924.x}
}

@article{Armillotta2016,
  author = {Armillotta, L. and Fraternali, F. and Marinacci, F.},
  title = {{Efficiency of gas cooling and accretion at the disc--corona interface}},
  journal = {Mon. Not. R. Astron. Soc.}, year = {2016}, volume = {462}, pages = {4157--4170},
  doi = {10.1093/mnras/stw1930}
}
\clearpage
\appendix
\begin{center}
\textbf{End Matter}
\end{center}

\textit{Data selection and timing.}---We intersected radio mode intervals from Table S2 of Ref.~\cite{Hermsen2013} and Table 2 of Ref.~\cite{Mereghetti2016} with the good times of each detector in \textit{XMM-Newton} observations 0671540201--0671540601 and 0743950101--0743950701. We extracted 0.5--2.0 keV events within $15''$ of the pulsar and estimated the background from a $35''$--$60''$ annulus, excluding a $30''$ circle around a neighboring source. We rejected 100 s intervals with full-field pn rates above $1.2~{\rm s}^{-1}$ at 10--12 keV. The pn exposures of 197.58 ks in B and 156.44 ks in Q contain 644 and 933 aperture photons. We used the radio ephemeris of Ref.~\cite{Mereghetti2016} to fold pn events into eight phase bins in three energy bands with edges at 0.5, 0.8, 1.2, and 2.0 keV. MOS1 and MOS2 each supply a six-band spectrum per mode.

NICER observations 1020210101--1020210134 (2017--2018) supply 61,740 counts in 125.08 ks, binned into ten energy bands and 16 phases per observation. Radio centroids from 17 Long Wavelength Array sessions~\cite{Kumar2025} scatter by 0.0068 rotations with the adopted ephemeris, well within one phase bin. The two X-ray observatories have independent phase offsets.

\textit{Forward model and priors.}---For stellar mass $M$ and radius $R$ we use $q=\sqrt{1-2GM/(Rc^2)}$, surface gravity $g=GM/(R^2q)$, and local photon energy $E/q$ for observed energy $E$. We fold the absorbed photon flux~\cite{Wilms2000} through each response before combining observations. In a detector band with total live time $t_d$, phase bin $p$ has exposure $t_p$ and predicted thermal counts $S_p$. The Poisson mean is $S_p+b t_p/t_d$, where $b$ includes sky, instrumental, and unpulsed source counts. We integrate over $b$ independently in each of 370 bands across cameras, modes, and NICER visits. For EPIC we use a Jeffreys prior on the off-source Poisson mean. The measured off-source counts then give a gamma distribution for the sky and detector background, scaled to the source region. For NICER it is lognormal with median equal to the SCORPEON prediction and logarithmic width $\ln 2$. We convolve each prior with a half-normal prior of scale $0.01~{\rm counts~s^{-1}}$ on additional steady emission.

The viewing and cap angles have independent Gaussian priors truncated to $(0^\circ,90^\circ)$. We take $M/M_\odot$ from a Gaussian with mean 1.28 and width 0.24 truncated at zero~\cite{Ozel2012}. The radius is uniform from 4 to 20 km subject to $R>3GM/c^2$ and the atmosphere tables' temperature and gravity limits. Distance and hydrogen column are lognormal with medians 0.75 kpc and $4.6\times10^{20}~{\rm cm}^{-2}$ and widths 0.20 and 0.50 dex, respectively~\cite{He2013,Mereghetti2016}. For the NICER exposure fraction the prior density is proportional to $f_{\rm Q}^{2.18}(1-f_{\rm Q})^{0.82}$ on $(0,1)$. Its mean, 0.636, is the Q fraction of the 14,521 FAST rotations~\cite{Cao2024}. We chose a standard deviation of 0.20 to allow for differences between epochs.

In Model~1 each mode has an independent cap radius uniform from $0^\circ$ to $90^\circ$ and the relative longitude is uniform from $-60^\circ$ to $60^\circ$. In Models~2--4 the common cap angular radius is uniform from $0^\circ$ to $90^\circ$. In Models~2 and 3 we draw the patch-to-cap angular radius ratio uniformly from zero to one and the near patch center uniformly over the area allowed by containment. Each phase offset is uniform on $[-0.5,0.5)$ cycles. We order two independent uniform draws of $k_{\rm B}T$ between 0.04 and 0.35 keV to set $T_{\rm Q}>T_{\rm B}$ in Model~1 and $T_{\rm hot}>T_{\rm cap}$ in Models~2 and 3. In Model~4 we draw the four temperatures independently over the same range without ordering. We use UltraNest~\cite{Buchner2021} with at least 2000 live points, requiring uncertainty below 0.2 in log evidence and effective sample size above 1000. The Bayesian evidence $Z$ is the likelihood averaged over the prior. We compare evidence ratios for fixed data and atmosphere.

\textit{Depth of the thermal perturbation.}---During a Q episode of duration $t_{\rm Q}$, heat can diffuse vertically over a distance of order $(\alpha_z t_{\rm Q})^{1/2}$. If $t_{\rm cool}\sim r_s^2/\alpha_h$, the ratio of this distance to $r_s$ is $[(\alpha_z/\alpha_h)(t_{\rm Q}/t_{\rm cool})]^{1/2}$. For isotropic transport the illustrative ratio of durations $50/10$ gives $\sqrt{5}$. The redshift cancels in the time ratio. The finite area of the heated patch, radiative losses, and the temperature gradient at the base determine whether appreciable heat reaches this depth. If the perturbation remains shallow, Eq.~\eqref{eq:diff} gives $t_{\rm cool}\sim(\Delta z)^2/\alpha_z$ when the vertical term dominates. If most of the stored energy escapes as radiation before it spreads laterally, the X-ray decline cannot be interpreted as a lateral diffusion time.

\textit{Comparison from Spitzer conductivity.}---For an unmagnetized, nondegenerate hydrogen plasma we use the classical prescription in Ref.~\cite{Armillotta2016}. With $T$ in kelvin and the electron density $n_e=\rho/m_p$ in $\mathrm{cm^{-3}}$, the conductivity and Coulomb logarithm are
\begin{align}
 \kappa_{\rm Sp}&=\frac{1.84\times10^{-5}\,T^{5/2}}{\ln\Psi}
       ~{\rm erg\,cm^{-1}\,s^{-1}\,K^{-1}},\nonumber\\
 \ln\Psi&=29.7+\ln[(T/10^6)/\sqrt{n_e}] .
 \label{eq:spitzer}
\end{align}
We set $c_p=5k_{\rm B}/m_p$ for ideal ionized hydrogen and use the median effective temperature $T=1.95\times10^6$ K from the fully ionized fit as a gas temperature scale. To specify the reference density, we use the grey atmosphere example of Salmi \textit{et al.}~\cite{atmosphere}. For incident electrons with Lorentz factor 10, the middle 80\% of energy deposition lies between Thomson depths $\tau_1\simeq0.043$ and $\tau_2\simeq0.42$. The column mass is $y=(\tau_2-\tau_1)/\kappa_{\rm T}\simeq0.95~{\rm g\,cm^{-2}}$ for Thomson opacity $\kappa_{\rm T}=0.398~{\rm cm^2\,g^{-1}}$. Isothermal hydrostatic balance gives a deposition thickness $h=2k_{\rm B}T\ln(\tau_2/\tau_1)/(m_p g)$ with a posterior median near 8 cm. Thus $\rho=y/h\simeq0.12~{\rm g\,cm^{-3}}$ gives $\ln\Psi\simeq4.1$ in Eq.~\eqref{eq:spitzer}.

This density characterizes the illustrative deposition layer only. At $10^{-4}~{\rm g\,cm^{-3}}$ and the same temperature, $\alpha_{\rm Sp}$ rises to $3.1\times10^5~{\rm cm^2\,s^{-1}}$. Neither reference density is measured. Strong magnetic fields and electron degeneracy can also alter the transport coefficients~\cite{Geppert2017}.
\end{document}